\newcommand{\PreprintAuthors}{%
  Yiqing Lu\quad Jiaxin Li\quad Chen Ye\quad Ziqi Liang \quad Tao Zhang \quad Jinyan Chen\quad Guanjun Jiang\\[2pt]
  Qwen Business Unit of Alibaba%
}
\documentclass[11pt]{article}
\ifdefined\PreprintAuthors
  \usepackage[preprint]{acl}
  \author{\PreprintAuthors}
\else
  \usepackage[review]{acl}
  \author{Anonymous}
\fi
\usepackage{times}
\usepackage{latexsym}
\usepackage[T1]{fontenc}
\usepackage[utf8]{inputenc}
\usepackage{microtype}
\usepackage{graphicx}
\usepackage{amsmath,amsfonts}

\providecommand*{\demourl}{}
\ifdefined\PreprintAuthors
  \ifx\demourl\empty
    \renewcommand{\demourl}{https://glue-yqlu.github.io/LongSpeakDemo/}
  \fi
\fi
\newcommand{\demofootnote}{%
  \ifdefined\PreprintAuthors
    \ifx\demourl\empty\else
      \footnote{Audio samples and interactive comparisons across systems
      are available on our \href{\demourl}{demo page}.}%
    \fi
  \fi
}

\title{LongSpeak: Mitigating Error Accumulation in\\Continuous Autoregressive Models for Long-Form TTS}

\begin{document}
\maketitle

\begin{abstract}
Continuous autoregressive models have shown
strong performance in speech synthesis, yet
maintaining reading accuracy and speaker
consistency over long generations remains
challenging. We investigate two mechanisms of
error accumulation. Text delivery can progressively
outpace speech, while acoustic deviations can
propagate as the model repeatedly conditions on
its own speech.
We present \emph{LongSpeak}, a continuous
autoregressive model for long-form zero-shot
text-to-speech. \emph{Adaptive Interleaving} allows
the model to request text at its own speaking
pace. \emph{On-Policy Continuation Training}
decouples history generation from continuation
supervision, allowing the model to generate a
variable-length acoustic history while retaining
a fixed, recorded continuation from the same
speaker.
Our analysis shows that, under a shared supervision
target, the flow-matching objective implicitly
penalizes disagreement between predictions
across generated histories. In controlled replays
with ten unseen speakers, on-policy training
reduces this disagreement by 78.9\%, even after
the generated history leaves the decoder's local
context.
We introduce \emph{Long-VoiceClone-ZH}, a
benchmark comprising 750 Mandarin text--prompt
pairs. Across these pairs, on-policy training
reduces the number of generations reaching the
per-block duration limit from 154 to one.
LongSpeak and \mbox{VoxCPM2} achieve comparable
character error rates (7.29\% and 7.57\%), while
LongSpeak exhibits a 79\% smaller decline in
speaker embedding similarity.
\end{abstract}

\section{Introduction}

Suppose a narrator reads the same passage twice,
pausing longer after a comma the second time.
The next sentence begins later, yet we expect
to hear the same voice. How can a speech
generator adapt to changes in pace while
sustaining that voice for several minutes?

In continuous autoregressive text-to-speech
(TTS) models such as DiTAR \citep{jia2025ditar},
a language model (LM) conditions a local diffusion
transformer (LocDiT) that generates one
\emph{patch} of continuous acoustic latents at a time.
Recent patches reach the decoder directly.
They also enter the LM alongside the text, so a
patch can influence predictions long after it
leaves the decoder's local context.

A fixed schedule keeps supplying words during
the pause. Resuming speech at the original pace
leaves that extra text lead intact. Waiting longer
to request the next words can close the gap.

Even perfectly timed words, however, provide
no new acoustic evidence of who is speaking.
If the voice changes slightly, the LM now draws
on that altered voice to predict how the next
word should sound. Each repetition gives the LM
another example of the altered voice.

To address both sources of error, our model,
\emph{LongSpeak}, learns when to request text and how
to continue from its own speech.\demofootnote{}
With \emph{Adaptive Interleaving}, the LM can adjust
the timing of each request to how long the
preceding words took to say. To test how
the model uses this flexibility, we shift a single
text block in a replay of generated speech and
measure how much of the shift carries over to
the next request.

\emph{On-Policy Continuation Training} addresses the acoustic history
the model encounters during training. Under
teacher forcing, the model has little practice
continuing from deviations it introduces itself.
During post-training it generates speech at its own
pace and learns to continue with a recording of
the same speaker. Histories of different lengths can thus
share the same recorded target. The squared
loss penalizes disagreement across histories
(Section~\ref{sec:acoustic}). We measure this disagreement
directly by varying the prefix for a fixed
continuation (Section~\ref{sec:history-probe}).

Long-TTS-Eval \citep{wang2025mgmomni} provides
texts but no voice prompts for zero-shot cloning.
To measure both reading accuracy and speaker
retention, we build \emph{Long-VoiceClone-ZH} by
pairing each of 250 Mandarin passages from
Long-TTS-Eval (\mbox{154--2,438} Chinese characters)
with three distinct voice prompts.

LongSpeak and VoxCPM2 \citep{zhou2026voxcpm2}
achieve similar character error rates (CER) on
long-form speech synthesis (Table~\ref{tab:mean-and-endpoint-asv}).
Yet the two systems differ substantially in how
well they preserve the reference voice as
generation proceeds. They start with virtually
identical speaker similarity (SIM)
scores, but LongSpeak has a higher closing SIM
score on 233 of the 250 passages.

The contrast between the two post-training
runs is most pronounced late in a reading.
With recorded history, the character error rate
rises by 21.47 percentage points from the first
quarter of the passage to the last. With on-policy
history, the increase is just 1.03 points
(Section~\ref{sec:history-results}).

\section{Related Work}

\paragraph{Acoustic history in DiTAR.}
DiTAR+ \citep{zhang2026ditarplus} highlights the risk
that a decoder will continue a familiar acoustic
pattern even when the LM calls for a change.
It changes how LocDiT uses acoustic history. Dilated Context
Sampling supplies distant patches alongside recent
ones to retain speaker cues. Hierarchical Acoustic
Masking limits access to past audio in early layers
to reduce reliance on nearby patches. Our analysis
follows the other route by which a patch reaches
the decoder, through the LM condition.
\citet{shen2026preference} show that resampling a
patch can alter later LM states without impairing
speech quality.

\paragraph{Stability of continuous representations.}
SemaVoice \citep{wang2026semavoice} uses a speech foundation model
to preserve semantic information in continuous features.
SphereVAE \citep{zhang2026spherevae} constrains latent norms to
limit drift. \citet{luo2026stable} link instability to overlapping
acoustic cues amplified along multiple guidance paths. Each mechanism
could alter the history the LM uses to plan subsequent speech.

\paragraph{When does the LM see each word?}
DiTAR and VoxCPM condition each acoustic prediction on the
full transcript \citep{jia2025ditar,zhou2025voxcpm}. In the
dual-streaming schedule described for dots.tts, one text token alternates with
one acoustic patch until the text runs out \citep{lian2026dots}.
In spoken dialogue, GLM-4-Voice generates 13 text tokens followed
by 26 discrete speech tokens per cycle \citep{zeng2024glmvoice}.
These ratios depend on the tokenizer and acoustic frame rate.
IST-LM relates the choice of ratio to both the distance between
aligned tokens and the availability of future text
\citep{yang2024istlm}.

Incremental TTS models can learn when to read
more text and when to speak
\citep{mohan2020incremental}. CTC-TTS uses word
alignments to interleave phonemes and speech tokens
\citep{liu2026ctctts}. Uni-Stream predicts speech
boundaries for overlapping windows that advance by
two words \citep{shi2026unistream}. In Adaptive
Interleaving, text blocks vary in length and each token
enters the LM once. Our experiments ask how
closely text delivery tracks speech over several
minutes and whether the voice remains stable.

\paragraph{Learning from generated history.}
ARDM-DPO \citep{liu2026ardmdpo} uses preferences between
DiTAR samples, while GROW \citep{yang2026grow} weights
samples by their relative rewards. The self-correction stage
of dots.tts \citep{lian2026dots} targets deviations along the
denoising trajectory. LongCat-AudioDiT2 \citep{xin2026longcat}
conditions a student on its own generated blocks during
distillation. In video, Resampling Forcing perturbs and
denoises recorded history before predicting the next frame
\citep{guo2025resampling}.

\citet{he2021exposure} study how language models
recover from changes to a prefix.
\citet{karan2026sampling} bring expert trajectories
closer to the base model's distribution while
preserving task content. A change of pace can
break the alignment between speech and targets.
We supervise a separate continuation.

\section{How Errors Accumulate}
\label{sec:condition}

In long-form speech synthesis, generation errors often manifest as misread or omitted words and a gradual drift away from the reference voice. These two forms of degradation need not occur together. A model may faithfully reproduce the text while losing the speaker’s voice, or preserve the voice while skipping words or phrases.

What allows small, local deviations to accumulate
over the course of a reading? We examine how
text delivery can fall out of step with speech and
how a model can reinforce acoustic deviations
as it conditions on its own speech.

\subsection{Temporal error accumulation}
\label{sec:temporal}

Consider two consecutive words in a passage.
A pause delays the second word. If its text still
arrives on schedule, the pause increases the time
between receiving the word and speaking it.
Returning to the original speaking rate preserves
that extra lead. Closing the gap requires the
speech to catch up or the text to slow down.

On the audio timeline, let $a_i$ denote the arrival
of word $i$ and $\tau_i$ its spoken onset. The
\emph{text lead} is $d_i=\tau_i-a_i$. We index words from zero.
Let $\Delta\tau_i=\tau_{i+1}-\tau_i$ denote the time
between successive word onsets and
$\Delta a_i=a_{i+1}-a_i$ the interval between their
corresponding text arrivals. The text lead at
word $n$ is then
\begin{equation}
 d_n=d_0+\sum_{i=0}^{n-1}(\Delta\tau_i-\Delta a_i).
 \label{eq:lead}
\end{equation}
Each local mismatch between speech production
and text delivery contributes to the cumulative
text lead.

Some lead gives the model time to plan. With
a fixed ratio, token counts determine $\Delta a_i$
regardless of how long the words take. Faster
speech can offset a pause, but successive delays
can also add up. The word being spoken then
lies further back in the LM's history with each
delay. The LM can receive the last word with
entire sentences still to say. Matching the overall
speaking rate leaves local variations unconstrained.

A fixed schedule cannot delay future text inputs in
response to a pause. Allowing the model to adjust
its request times gives it a way to reduce the
accumulated lead without having to accelerate its
speech.

\subsection{Acoustic error accumulation}
\label{sec:acoustic}

Suppose each word reaches the model at precisely the right time. Would this alone suffice to preserve the speaker’s voice?

Even with perfectly timed text input, the model still conditions on its own speech. A slight change in timbre in one generated patch can therefore influence subsequent predictions.
If the decoder reproduces the change, the altered
voice now occupies two patches of the acoustic
history. Repetition can thus turn a brief deviation
into a persistent feature of the voice. Even with the
same text and speaker prompt, two readings can
exhibit markedly different acoustic responses to
an identical text block
(Figure~\ref{fig:boundary}, Appendix~\ref{app:paired}).

How does the loss penalize sensitivity to the
history? Consider a model with DiTAR's
architecture trained by flow matching along
a straight path from noise $\epsilon$ to a recorded
patch $z$. The decoder minimizes squared error
against the target velocity $v^*=z-\epsilon$.

For a given speaker and transcript, let $H$
denote the earlier speech and the timing of text
requests. Suppose different histories share a
recorded continuation. Fix the target patch,
all preceding patches in that continuation, its
text schedule, the flow time and the noise.
Only $H$ varies.

Let $f_\theta(H)$ denote the predicted velocity and
$\bar f=\mathbb{E}_H f_\theta(H)$ its mean. For independent
draws $H,H'$ from the same history distribution,
\begin{equation}
\begin{aligned}
 &\mathbb{E}_H\|f_\theta(H)-v^*\|^2
    = \|\bar f-v^*\|^2 \\
 &\quad + \tfrac12\mathbb{E}_{H,H'}
    \|f_\theta(H)-f_\theta(H')\|^2 .
\end{aligned}
\label{eq:history}
\end{equation}
The first term measures how far the mean
prediction is from the target. The second penalizes
disagreement between predictions for different
histories that share that target. Even if the mean
prediction is correct, the loss grows as these
predictions diverge.

The choice of histories determines which
deviations the loss can penalize. Fixing both
the speech and the timing of text requests makes
the second term zero, even if the model is
highly sensitive to its own mistakes. Sampling
histories from the model brings those mistakes
into the training distribution. This constrains
variation in the predicted velocity, which can
reflect prosody and timing as well as timbre.

This analysis suggests that training on
self-generated histories could reduce the model’s
sensitivity to its own acoustic deviations. Doing
so requires addressing two challenges. How can
training capture the diversity of histories
encountered during inference? And how can the same
supervision target remain valid when those
histories differ in duration, speaking rate, and
text alignment?

\section{Mitigating Error Accumulation}
\label{sec:method}

The two mechanisms discussed in
Section~\ref{sec:condition} motivate complementary
changes to continuous autoregressive speech
generation. Adaptive Interleaving allows the model to
adapt text delivery to its own speaking pace. This
flexibility, however, complicates supervision on
self-generated histories, since the model may no
longer follow the temporal alignment of a
recording. On-Policy Continuation Training addresses this challenge by allowing
the history to vary in duration while keeping the
continuation fixed.

\subsection{Adaptive Interleaving}
\label{sec:dynamic}

\paragraph{Anchoring text to speech.}
Adaptive Interleaving teaches the LM to request each
text block shortly before it speaks the first word in
that block. A longer pause can delay the next request,
while faster speech can bring it forward.

Matching the average speaking rate cannot guarantee
this timing for individual words. ARIA in
Qwen3.5-Omni \citep{qwen2026omni} caps the
speech-to-text token ratio of each prefix at the ratio
for the full utterance. This bound still allows a word
to arrive long before the model speaks it.

Adaptive Interleaving requires only approximate word
alignments. To accommodate alignment errors, we group
words into blocks and introduce each block slightly
ahead of its estimated onset. This gives the model a
margin for timing errors while keeping the text close
to the speech it describes.

We tokenize the
transcript once and group words into blocks of
roughly 2--10 tokens, favoring breaks at pauses and
punctuation. No boundary splits a word or token.

The first block precedes all speech. For each later
block $X_j$, let $\hat{\tau}_j$ denote the estimated onset
of its first word. Inserting $X_j$ at time $a_j$ in the
recording, after $n_j$ acoustic patches, gives
\[
   \ldots,\ z_{n_j},\ X_j,\ z_{n_j+1},\ \ldots,
\]
where $z_t$ denotes patch $t$. We sample $a_j$ uniformly
from patch boundaries with estimated \emph{text lead}
\[
  0.4\,\mathrm{s} \leq \hat{\tau}_j-a_j \leq 0.8\,\mathrm{s}.
\]
Blocks retain their original order and merge if they
share a boundary. The patches between successive
insertions form an audio block.

Each patch spans 200\,ms. For a word expected at
3.0\,s, the block can therefore arrive at 2.2, 2.4,
or 2.6\,s. All three times precede the word even
if it actually starts at 2.8\,s. Resampling these
boundaries exposes the LM to the same words
after different amounts of speech.

\begin{figure*}[t]
  \centering
\includegraphics[width=\textwidth]{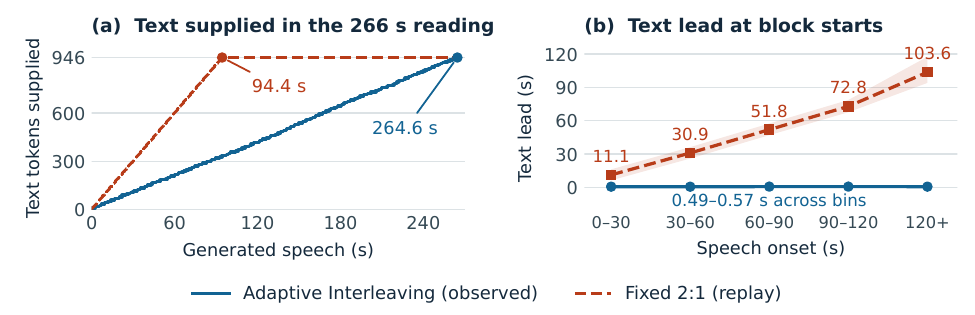}
  \caption{When does the LM receive the words it speaks? (a) Cumulative text input during a
  266\,s reading. Dots mark the last text input. (b) Median time between the arrival of a block and the onset
  of its first character across 300 readings in a separate timing experiment. Shading spans the middle 50\% of matched boundaries. The dashed
  curves replay two tokens per audio patch on the same speech timelines.}
  \label{fig:timing}
\end{figure*}

\paragraph{Learning when to switch.}
The sampled boundaries provide binary pseudo-labels
for a shared classifier trained on LM states with
cross-entropy loss. The last position in each block
carries the label \textsc{switch} and all earlier
positions carry \textsc{continue}. In the final text
block, \textsc{switch} falls on the end-of-text marker.

At inference, the LM needs neither timestamps nor
a preset lead. After a text token, \textsc{switch}
starts an audio block. After a patch, it requests the
next text token if one remains. A separate predictor
decides when to stop speaking.

On the timeline in Figure~\ref{fig:timing}(a),
a fixed schedule of two tokens per patch would
supply the last of 946 tokens at 94.4\,s. Adaptive
Interleaving delivers the final block just 1.4\,s
before the reading ends.

Timely text tells the model which words come
next. How it voices those words still depends
on its recent speech. Under teacher forcing,
that speech comes from a recording.

\subsection{On-Policy Continuation Training}
\label{sec:rollout}

To train on the histories in Equation~\ref{eq:history},
we need a reliable point at which to resume
supervision. Adapting Resampling Forcing \citep{guo2025resampling}
directly would perturb and denoise a recording
while keeping its patch count and text schedule.
In free generation, a single pause can put the
model a word behind the recording.

\emph{We let the duration of the history vary while
keeping the first acoustic target fixed.} Let A and B
be consecutive responses from the same speaker,
with transcripts $x_A$ and $x_B$. We omit the
intervening user turn and let the model read $x_A$.
B's first recorded patch is always the next target.

\paragraph{Sampling the history.}
Given $x_A$ and a speaker embedding $s$ extracted
from B, the current model generates $T$ patches
$\hat z^A_{1:T}$ without access to A's recording or
word timings. Both the acoustic patches and
the timing of text requests are \emph{on-policy}.
Sampling runs without gradient tracking.

\paragraph{Joining A and B into one utterance.}
To avoid signaling a fresh start at B, we remove
A's end-of-text and end-of-audio markers and
B's start-of-audio marker during replay. No
padding separates the last patch of A from
the first patch of B.

To give B's opening words the usual lead time,
we split its first text block into a prefix $P$ and a
remainder $R$ at a boundary shared by words and
tokens. The last two patches of A fall between
$P$ and $R$ in the replay sequence.
\[
  \ldots,\ P,\ \underbrace{\hat z^A_{T-1},\ \hat z^A_T}_
  {\textnormal{last 0.4\,s of A}},\ R,\ z^B_1,\ \ldots
\]
The lead window in Section~\ref{sec:dynamic} applies to
the first word of each part. The acoustic patches
stay in order. Since $P$ enters only during replay,
it cannot influence the speech sampled for A.

\paragraph{Learning from the continuation.}
Recomputing LM states during replay lets
gradients from B update the aggregate encoder
that processes A while the sampled patches
stay fixed. Let $H_j$ denote the history before
patch $j$ of B, including the text supplied so far
and the recorded patches $z^B_{<j}$. The acoustic
loss over the $T_B$ patches of B is
\[
  \mathcal{L}_{B} =
  \frac{1}{T_B}\sum_{j=1}^{T_B}
  \ell_{\rm diff}\bigl(z^B_j\mid H_j,s\bigr).
\]
For fixed diffusion time and noise, the loss
\mbox{$\ell_{\rm diff}=\|f_\theta(H_j,s)-v_j^*\|^2$} targets the
recorded patch minus the noise. For each patch
of B, one sample of A gives a Monte Carlo
estimate of the expected loss on the left of
Equation~\ref{eq:history}. The shared target implicitly
penalizes disagreement across histories.

Only the first patch of B directly follows a
generated acoustic patch in the local decoder. For
subsequent patches, the decoder receives recorded
acoustic context, while the LM can still condition
on the generated history. Supervision on B can
therefore constrain the influence of earlier
generation errors through the LM even after they
have left the decoder's local context.

The model never requested $P$, so we mask
action labels through $P$. A's last two patches
carry \textsc{continue} and \textsc{switch}, respectively,
so the second requests $R$. Only B incurs acoustic
and stop losses, with a positive stop label only
on its last patch. If sampling or joining fails,
training uses the recording of B alone.

\section{Experiments}
\label{sec:experiments}

\paragraph{Model and training data.}
LongSpeak follows the patch-based design of DiTAR \citep{jia2025ditar}. Its aggregate encoder,
a four-layer Llama Transformer \citep{touvron2023llama},
maps eight 40\,Hz latent frames to one patch
embedding. Before each embedding enters the LM,
a residual FiLM layer \citep{perez2018film} modulates
it with the speaker x-vector from the prompt.
The 28-layer LM, initialized from Qwen3-1.7B \citep{yang2025qwen3},
conditions a six-layer diffusion transformer (DiT)
that generates the next patch.

Our internal training data include one million
hours of Chinese and English speech in clips of
up to 30\,s and 60,000 hours of Chinese speech
in recordings of up to 120\,s.

\paragraph{Long-VoiceClone-ZH.}
The benchmark covers six genres and five length
groups of 50 passages each. Median passage
lengths for L1--L5 are 294, 584.5, 893, 1,287
and 1,656.5 Chinese characters, respectively.

The 750 voice prompts comprise 300 recordings
from Emilia-ZH \citep{he2024emilia} and 450 from
DiDiSpeech-2 \citep{guo2021didispeech}.
Each passage has three distinct 4--7\,s prompts,
one per pitch range. Appendix~\ref{app:pairings} gives the
genre distribution and prompt selection criteria. Table~\ref{tab:mean-and-endpoint-asv} reports each
metric over the full benchmark.

\begin{table*}[t]
\centering
\small
\setlength{\tabcolsep}{4pt}
\renewcommand{\arraystretch}{1.14}
\begin{tabular*}{\textwidth}{@{\extracolsep{\fill}}lrrrr@{}}
\hline
System & CER (\%)$\downarrow$ & Mean SIM$\uparrow$ & SIM Drop$\downarrow$ & CER $\geq 20\%$ ($n$)$\downarrow$ \\
\hline
VoxCPM2 & 7.57 & 0.6219 & 0.2413 & 81 \\
dots.tts-soar & 58.35 & 0.6386 & 0.1491 & 517 \\
\hline
Fixed Interleave (2:1) & 53.24 & 0.4514 & 0.4367 & 487 \\
Adaptive Interleaving & 24.16 & 0.6578 & 0.3572 & 353 \\
Adaptive Interleaving with KV window and RoPE cap & 16.06 & 0.6867 & 0.2462 & 191 \\
\quad + Recorded History & 15.57 & 0.6858 & 0.2285 & 187 \\
\quad + On-Policy Continuation Training (\textbf{LongSpeak}) & \textbf{7.29} & \textbf{0.7474} & \textbf{0.0513} & \textbf{31} \\
\hline
\end{tabular*}
\caption{Zero-shot voice cloning on all 750 Long-VoiceClone-ZH pairs. Both indented rows start from the same
windowed checkpoint. SIM Drop is opening minus closing speaker similarity. The last column counts
readings with CER of at least 20\%, including those that stop early.}
\label{tab:mean-and-endpoint-asv}
\end{table*}

\paragraph{Systems.}
Each system reads the passage in a single pass
with the same voice prompt, without
a prompt transcript or a reset between sentences.
We use VoxCPM2 in reference mode and give
dots.tts-soar \citep{lian2026dots} the full text upfront.
Appendix~\ref{app:inference} reports dual-streaming results.

To test how text scheduling affects generation,
we train Fixed Interleave (2:1) and Adaptive
Interleaving on the same data for 60,000 steps
each, both without a sliding window.

For longer contexts, we continue training the
Adaptive Interleaving model for another 70,000
steps with a sliding window over the key--value
(KV) cache and a cap on the distance to the first
audio input in rotary position embeddings (RoPE).
Two 1,000-step post-training runs start from this
checkpoint, one with recorded histories and the
other with on-policy histories (LongSpeak).

\paragraph{Scoring.}
CER compares an automatic speech recognition
(ASR) transcript with the entire input, including
any unread suffix. We ignore punctuation and
whitespace. SIM is the cosine similarity between
speaker embeddings of the prompt and generated
speech, extracted using WavLM-Large
\citep{chen2021wavlm} and ECAPA-TDNN.
Following \citet{lim2026speaking}, we track speaker
similarity over time. Mean SIM averages the
minute scores within a reading. SIM Drop is the
opening score minus the closing score, using
windows of 10\,s or half the reading, whichever
is shorter. This keeps the windows disjoint
even for very short outputs.

Every system contributes all 750 readings,
including early stops. We average over the three
prompts for each passage, then equally over the
250 passages. Confidence intervals for these
comparisons use 20,000 paired bootstrap
samples of passages
(Appendix~\ref{app:analysis}).

\subsection{When does text scheduling matter?}
\label{sec:timing}

Section~\ref{sec:temporal} motivates two
predictions for Adaptive Interleaving. If the LM
times its requests to the speech, the lead should
change little even over many words. If a block
arrives early, the LM should also wait longer
before requesting the next one.

Both tests vary the timing of text delivery while
holding the generated speech fixed
(Appendix~\ref{app:timing}).

\paragraph{Does the text lead grow?}
Figure~\ref{fig:timing}(b) compares schedules on the same
readings generated by Adaptive Interleaving
without a KV window. Despite receiving no
timestamps or preset lead at inference, the model
requests text about half a second before speaking
it. Across the five time bins, median lead ranges
from 0.49 to 0.57\,s (Table~\ref{tab:lead-by-onset}).
It is 0.55\,s both in the first
30\,s and beyond the two-minute training limit
(1,429 matched blocks in 117 readings). Replaying
fixed 2:1 on the same speech gives 11.1 and
103.6\,s, respectively.

Could a better ratio close the gap? We fit a
constant delivery rate to the aligned speech
onsets in each reading. Table~\ref{tab:span} reports the
mean absolute change in lead over $k$ blocks,
$|d_{i+k}-d_i|$. As $k$ increases from 1 to 8, this
change rises from 0.394 to 1.065\,s at the fitted
rate and from 0.120 to 0.131\,s with Adaptive
Interleaving.

\paragraph{Does a timing shift carry over?}
We replay LongSpeak's readings of three
Long-VoiceClone-ZH passages (55, 213 and 314).
At each of 182 eligible boundaries, we shift one
text block 0.4\,s earlier in one replay and 0.4\,s
later in another. In 253 of the 364 trials, the
next request falls on the same audio patch as
in the unshifted replay (Table~\ref{tab:shift}).

\begin{figure*}[t]
\centering
\includegraphics[width=\textwidth]{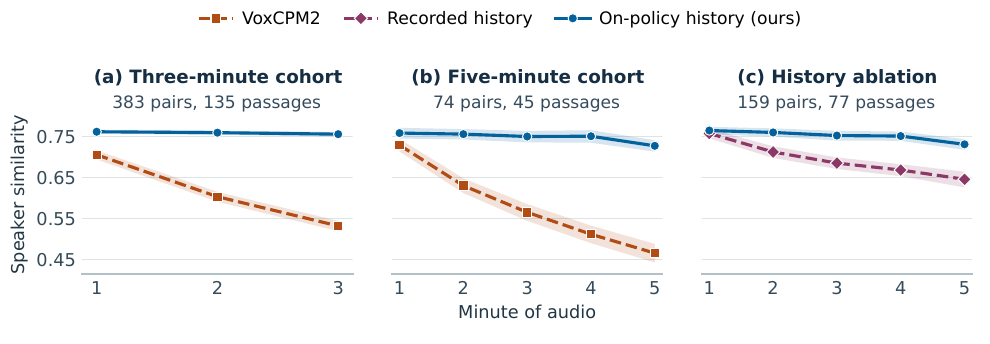}
\caption{Speaker similarity to the prompt over time. Panels (a) and (b) compare LongSpeak (on-policy history)
with VoxCPM2 over three and five minutes. Panel (c) compares the two post-training runs. Each panel follows
the same passage--prompt pairs throughout, requiring a score for every full minute from both models.
Shading shows pointwise 95\% bootstrap intervals.}
\label{fig:matched-asv}
\end{figure*}

\paragraph{Reading accuracy.}
A model can receive every word and still lose
its place. In free generation on Long-VoiceClone-ZH,
the fixed 2:1 schedule delivers the full text on
all 750 trials. Yet mean CER reaches 53.24\%,
compared with 24.16\% for Adaptive Interleaving
(Table~\ref{tab:mean-and-endpoint-asv}). The two systems
also differ in how they limit generation length
(Appendix~\ref{app:analysis}).

Adaptive Interleaving lowers CER relative to the
fixed 2:1 schedule on 212 of 250 passages. Yet
on 47 of those 212, the drop in SIM from the
opening to the closing window is larger. Gains
in reading accuracy do not always translate
into better speaker retention.

\subsection{How well do models preserve the voice?}
\label{sec:retention}

\paragraph{Speaker retention.}
LongSpeak generates 44.4 hours of speech across
all 750 pairs, averaging 3\,min 33\,s per reading
including early stops (Appendix~\ref{app:analysis}).
LongSpeak and VoxCPM2
start with nearly identical mean SIM scores
(0.7608 and 0.7609). By the closing window,
the scores are 0.7095 and 0.5196, a gap
of 0.190 \mbox{(95\% CI 0.174--0.206)}. LongSpeak's
mean SIM Drop is 79\% smaller.

\paragraph{When does the gap open?}
The gap is already apparent by the second
minute (Figure~\ref{fig:matched-asv}(a)). On the 383 pairs
with three scored minutes in both systems,
mean SIM falls by 0.173 for VoxCPM2 and
0.006 for LongSpeak from minute one to three.
Among the 74 pairs with five scored minutes in both
systems, mean SIM falls by 0.262 for VoxCPM2 and
0.031 for LongSpeak from the first minute to the
fifth (Figure~\ref{fig:matched-asv}(b)).

\paragraph{Reading accuracy and early termination.}
The two systems have similar mean CER
(7.29\% for LongSpeak and 7.57\% for VoxCPM2).
The paired difference of $-0.28$ percentage
points has a 95\% interval of $[-1.32,0.71]$.
CER reaches 20\% in 31 LongSpeak readings
and 81 VoxCPM2 readings.

\newpage
The two metrics often favor different systems.
Across the full benchmark, LongSpeak has a
smaller SIM Drop on 242 of 250 passages,
including 182 of the 188 that VoxCPM2 reads
more accurately.

These results illustrate why speaker retention
must be interpreted alongside reading accuracy.
A model that stops prematurely has less time to
drift. For instance, dots.tts-soar shows a smaller
mean SIM Drop than VoxCPM2, yet 133 of its
750 readings last less than 20\,s. Full-passage
CER counts the unread text as deletions.

\paragraph{Short-form voice cloning.}
Although we focus on long passages, short
utterances remain common in zero-shot voice
cloning. Table~\ref{tab:short-cloning} reports LongSpeak's CER and
SIM on \mbox{Seed-ZH} and \mbox{Seed-ZH-Hard} from
Seed-TTS Eval \citep{anastassiou2024seedtts}.

\begin{table}[!ht]
\centering
\small
\setlength{\tabcolsep}{3pt}
\renewcommand{\arraystretch}{1.12}
\begin{tabular*}{\columnwidth}{@{\extracolsep{\fill}}lrrr@{}}
\hline
Test set & Pairs & CER (\%)$\downarrow$ & SIM$\uparrow$ \\
\hline
Seed-ZH & 2,020 & 1.04 & 0.742 \\
Seed-ZH-Hard & 400 & 6.90 & 0.711 \\
\hline
\end{tabular*}
\caption{Short-form voice cloning with LongSpeak.}
\label{tab:short-cloning}
\end{table}

\newpage
\subsection{Training on generated history}
\label{sec:history-results}

Further training with a KV window and RoPE cap
lowers both CER and SIM Drop (Table~\ref{tab:mean-and-endpoint-asv}).
How much does the choice of history matter?

\paragraph{Does training on recorded speech suffice?}
We post-train two copies of this checkpoint for
1,000 steps each, using the same loss weights,
supervision on B and procedure for joining A and B,
including the action labels between $P$ and $R$
(Section~\ref{sec:rollout}). One uses A's recorded speech
and word alignments. In the other, the model
generates A and decides when to request text.

With recorded histories, mean SIM Drop falls
only slightly, from 0.2462 to 0.2285. With
on-policy histories, it falls to 0.0513.
LongSpeak shows a smaller decline on 218 of
250 passages.

\paragraph{Can the model sustain generation?}
With recorded histories, 154 of 750 readings
stop at the 40-second limit for a single audio
block. With on-policy histories, only one does. Fewer
deletions account for 89\% of the reduction in CER.

From the first quarter of the reference text
to the last, CER rises by 21.47 percentage points
with recorded histories and by just 1.03 points
with on-policy histories, a difference of 20.44
points (95\% CI 17.59--23.33).

\paragraph{Comparing the same words.}
The 155 pairs in which either model stops at the
block limit account for 74.9\% of the overall gap in SIM
Drop. Does the gap persist when both models
keep reading? We examine the 534 pairs in which
neither stops at the limit and both have CER
below 20\%. For each pair, we locate the earliest
and latest non-overlapping 40-character spans we
can align in both readings. Between these spans,
mean SIM falls by 0.0960 with recorded histories
and 0.0508 with LongSpeak, a difference of 0.0452
(95\% CI 0.0367--0.0539, Appendix~\ref{app:progress}).

\paragraph{When does the advantage emerge?}
On the 159 pairs with five scored minutes in both
systems (Figure~\ref{fig:matched-asv}(c)), LongSpeak's SIM advantage
grows from 0.007 in minute one to 0.085 in minute
five, a gain of 0.078 (95\% CI 0.061--0.095).

\subsection{Sensitivity to generated histories}
\label{sec:history-probe}

Does on-policy training reduce sensitivity to
generated history (Section~\ref{sec:acoustic})? We test 70
segment pairs from 10 speakers excluded from
training. For each pair, LongSpeak generates two
independent readings of A. Both models replay
these histories to predict B with the same text
schedule, speaker embedding, flow time and noise.
For patch $j$ of B, we estimate the disagreement
in Equation~\ref{eq:history} per coordinate ($m=256$) as
\[
  D_j=\frac{1}{2m}\|f_\theta(H_j)-f_\theta(H'_j)\|^2.
\]
We average over pairs within each speaker, then
give all 10 speakers equal weight regardless of
how many pairs they contribute (Appendix~\ref{app:probe}).

\begin{table}[!ht]
\centering
\small
\setlength{\tabcolsep}{2.5pt}
\begin{tabular*}{\columnwidth}{@{\extracolsep{\fill}}lrrrr@{}}
\hline
Training & $D_1$ & $\bar D_{2\text{--}5\,\mathrm{s}}$ & $\bar D_{j>1}$ & MSE \\
\hline
Recorded & 77.087 & 2.392 & 2.057 & 0.8265 \\
On-policy & \textbf{8.520} & \textbf{0.571} & \textbf{0.433} & 0.8196 \\
\hline
\end{tabular*}
\caption{Per-coordinate velocity disagreement ($D$, in
units of $10^{-3}$) at the first patch of B, at 2--5\,s and
over patches $j>1$. Unscaled MSE covers all of B.}
\label{tab:probe}
\end{table}

From patch 2 onward, both replays supply the
same preceding patch of B. The generated prefix
can then affect the decoder only through the LM.

Over these patches, LongSpeak lowers mean
disagreement for all 70 pairs (Table~\ref{tab:probe}).
The reduction across speakers is 78.9\% (95\% CI
70.8--85.6\%). Even 2--5\,s into the recorded
continuation, disagreement remains 76.1\% lower.

For $j>1$, mean disagreement falls from 0.251\%
of target MSE to 0.053\%. Overall target MSE
falls by just 0.84\%. In continuous autoregressive
speech models, one-step prediction error can thus
mask large differences in sensitivity to generated
history.

\section{Conclusion}

A model can lose its place in the text or drift
away from the reference voice while new words
continue to arrive. Adaptive Interleaving limits
the buildup of timing errors. The median text
lead stays close to half a second even beyond
the longest training clips. On Long-VoiceClone-ZH, Adaptive Interleaving
has less than half the mean CER of the fixed
2:1 system.

Even with timely text, the model must rely on
its own speech. On-Policy Continuation Training lets the model
set its pace while a recorded continuation provides
a fixed target. In controlled replays, LongSpeak's
predictions are less sensitive to the generated
prefix even after it leaves the decoder's local
context. As generation proceeds, the advantage
of training on self-generated histories grows
in both speaker retention and reading accuracy.

\section*{Limitations}
Despite the smaller SIM Drop after on-policy
training, the cloned voice can still drift over
several minutes. It remains unclear whether
training on self-generated speech helps prevent
small acoustic deviations from accumulating,
helps the model recover once the voice has
drifted, or both. Stability over longer periods
remains untested. The history ablation changes
both speech and request timing, so their
individual contributions remain unclear.

All evaluations are in Mandarin. LongSpeak uses
x-vector conditioning. We did not test in-context
cloning from a recording and its transcript.

Assessing speaker identity over several minutes
poses challenges for listening studies. A single
utterance-level rating may obscure when and to
what extent the voice drifts. We therefore track
SIM over time with a speaker verification model. Whether
these trajectories reflect listeners' perceptions
of speaker identity remains to be investigated.

Reading errors persist even when the model
keeps pace with the text. Prompt sources vary
with passage length.

\bibliography{references}
\clearpage
\appendix
\newcommand{\sourceid}[1]{{\fontencoding{OT1}\fontfamily{cmtt}\selectfont\detokenize{#1}}}
\twocolumn[{
\begin{minipage}{\textwidth}
\section{Long-VoiceClone-ZH Benchmark}
\label{app:pairings}
\small
We group passages by length separately for each prompt source, with 50 passages per group.
L2 and L3 therefore overlap at 625--777 Chinese characters. The pairing index specifies each passage's group.
\par\medskip
{\centering\small
\setlength{\tabcolsep}{2.5pt}
\renewcommand{\arraystretch}{1.24}
\begin{tabular*}{\linewidth}{@{\extracolsep{\fill}}llrrrrrrr@{}}
\hline
Group & Range & Median & News & Papers & Fiction & Speeches & Dialogue & Encyclopedia \\
\hline
L1 & 154--433 & 294 & 10 & 13 & 1 & 12 & 9 & 5 \\
L2 & 440--777 & 584.5 & 11 & 12 & 1 & 13 & 12 & 1 \\
L3 & 625--1,108 & 893 & 7 & 5 & 7 & 5 & 11 & 15 \\
L4 & 1,121--1,475 & 1,287 & 8 & 5 & 7 & 3 & 10 & 17 \\
L5 & 1,476--2,438 & 1,656.5 & 4 & 9 & 7 & 8 & 11 & 11 \\
\hline
\end{tabular*}\par}
\par\medskip
\end{minipage}
}]

\paragraph{Source records.}
Each passage uses the full \sourceid{text_norm} field
from the \sourceid{long_tts_eval_zh} split of Long-TTS-Eval
(revision \sourceid{fccd057bd969}). The prompts for L1--L2
come from Emilia-ZH (revision \sourceid{fc71e07e8572})
and those for L3--L5 from DiDiSpeech-2 via
Seed-TTS Eval.

\paragraph{Prompt selection.}
Each passage has three 4--7\,s recordings, one
per pitch range (low, middle and high) based
on median fundamental frequency. The order
varies by passage.

We require an exact match between normalized
ASR and reference transcripts, DNSMOS P.835
scores of at least 3.3 (SIG), 3.8 (BAK) and
3.0 (OVRL), and a cosine similarity of at least
0.60 between CAM++ embeddings of the two
halves of each recording.

\paragraph{Audio preparation.}
We use the DiDiSpeech-2 WAV files as distributed
by Seed-TTS Eval and resample complete
Emilia-ZH recordings from 44.1 to 24\,kHz with
SoXR at very high quality. All prompts are mono
16-bit PCM at 24\,kHz.

\newpage
\paragraph{Benchmark availability.}
The supplementary file
\sourceid{Long-VoiceClone-ZH.tsv} lists all 750
text--prompt pairs, one per row. It contains
identifiers and metadata only. The passages and
recordings are available from their respective
source datasets.%
\ifdefined\PreprintAuthors
  \ifx\demourl\empty\else
    \space The \href{\demourl}{demo page} links to the index.%
  \fi
\fi

\paragraph{Using the index.}
The \sourceid{passage_id} identifies the Long-TTS-Eval
text. The \sourceid{prompt_corpus} and \sourceid{prompt_id}
identify the reference recording by its Emilia-ZH
utterance ID or DiDiSpeech-2 WAV filename.
Each row also gives the genre, Chinese character
count, length group and pitch range.

The \sourceid{pair_id} combines the passage ID with
one of three suffixes (\sourceid{__v0}, \sourceid{__v1} or
\sourceid{__v2}). These distinguish the three prompts
for a passage. Use \sourceid{pitch_group} to recover the
pitch range, since the same suffix can denote
different ranges across passages.

\clearpage
\section{Training and evaluation details}
\label{app:analysis}

Table~\ref{tab:training-stages} summarizes the training
schedule. Fixed Interleave (2:1) and Adaptive
Interleaving each train for 60,000 steps. Only
Adaptive Interleaving continues for a further
70,000 steps with a KV window and a RoPE
distance cap. The resulting checkpoint serves as
the starting point for both post-training runs.
All stages use AdamW, a global batch size of 64
and a sequence length of 11,520.

\begin{table}[!ht]
\centering
\small
\setlength{\tabcolsep}{2pt}
\renewcommand{\arraystretch}{1.12}
\begin{tabular*}{\columnwidth}{@{\extracolsep{\fill}}lrrr@{}}
\hline
 & Initial & Windowed & Post-training \\
\hline
Steps & 60,000 & 70,000 & 1,000 \\
Peak LR & $10^{-4}$ & $5\times10^{-5}$ & $3\times10^{-5}$ \\
Minimum LR & $5\times10^{-5}$ & $3\times10^{-5}$ & $10^{-5}$ \\
KV window & None & 10 & 10 \\
RoPE cap & None & 256 & 256 \\
\hline
\end{tabular*}
\caption{Training settings by stage. Step counts are per
run within each stage. LR denotes learning rate.
The KV window is measured in blocks per modality.}
\label{tab:training-stages}
\end{table}

\subsection{Adaptive Interleaving}
\label{app:adaptive}

\paragraph{Acoustic representation.}
For 24\,kHz speech, our in-house waveform
variational autoencoder (VAE) produces one
32-dimensional latent vector every 600 samples
(25\,ms). The aggregate encoder groups eight of
these 40\,Hz frames into a 200\,ms patch. The LM
thus receives five acoustic inputs per second,
one per 4,800 waveform samples. The VAE
decoder converts the generated latents back to
a waveform.

\paragraph{Training alignments.}
We obtain word-level timestamps for the training
recordings using Qwen3-ForcedAligner-0.6B
\citep{shi2026qwen3asr}.

\paragraph{Action supervision.}
The shared classifier in Section~\ref{sec:dynamic}
predicts \textsc{continue} or \textsc{switch} at both text
and audio positions. We average its cross-entropy
separately over unmasked text tokens and
unmasked audio patches before applying the
weights. The combined acoustic and action loss is
\[
  \mathcal{L} = \mathcal{L}_{\mathrm{diff}}
  + 0.25\,\mathcal{L}_{\text{text\_action}}
  + \mathcal{L}_{\text{audio\_action}} .
\]
Here $\mathcal{L}_{\mathrm{diff}}$ is the mean squared error
in the predicted flow velocity over supervised
patches. The stop predictor has a separate loss.

\subsection{On-Policy Continuation Training}

\paragraph{Sampling.}
The continuation task
(Section~\ref{sec:rollout}) accounts for 80\% of the
sampling weight. Standard and long-form TTS
each account for 10\%. The recordings for A
last 30--100\,s and those for B at least 5\,s. During
rollouts, the model reads A at its own pace, subject
to a limit of 150 patches per audio block.

\paragraph{Action labels.}
The two action losses retain the weights in
Appendix~\ref{app:adaptive}. With probability 0.1,
we attempt to move text blocks ahead of the
usual lead window in an aligned recording. On
perturbed schedules, only the two actions at the
join receive supervision. The penultimate patch
of A carries \textsc{continue}, and the last carries
\textsc{switch} to request $R$ (Section~\ref{sec:rollout}).
Audio switches receive no additional loss.

\paragraph{Stopping.}
The stop predictor incurs binary cross-entropy
at each supervised patch. The final patch incurs
an additional loss of $-0.05\log p_{\rm stop}$, where
$p_{\rm stop}$ is the predicted probability of stopping.
In a joined example, only B contributes to the
stop loss, and only its last patch receives the
additional penalty.

\subsection{Inference and evaluation}
\label{app:inference}

\paragraph{Long-form decoding.}
Training rollouts and inference use ten diffusion
steps. All three windowed systems cache the
prompt, the first audio input and up to ten blocks
per modality across sentence and paragraph
boundaries. We cap the RoPE distance from the
current position to the first audio input at 256.

At inference, systems with Adaptive Interleaving
allow up to 200 patches (40\,s) per audio block.
Fixed Interleave (2:1) caps total output at 300\,s
for L1--L2 and 600\,s for L3--L5. VoxCPM2 allows
$\min(5120,6N+10)$ acoustic steps for $N$ target
tokens. For dots.tts-soar, we score up to 3,750
steps (600\,s) per reading. All readings that
reach a limit remain in the evaluation.

\paragraph{Fixed-rate interleaving in dots.tts-soar.}
We also evaluate the dots.tts-soar checkpoint
from Table~\ref{tab:mean-and-endpoint-asv} in its native
dual-streaming mode, which alternates one text
token with one 160\,ms acoustic patch. Across the
same 750 text--prompt pairs, mean CER rises from
58.35\% with full-text input to 65.91\% with fixed
1:1 interleaving. Although the model receives the
entire transcript in every trial, 675 of the 750
readings have a CER of at least 20\%. These results
illustrate that consuming the entire input does
not guarantee accurate reading.

\paragraph{Reading duration.}
Across all 750 pairs, \mbox{LongSpeak} generates
44.4 hours of speech, with a mean duration of
213.1\,s and a median of 201.8\,s. Of these readings,
194 last at least five minutes and 102 last at least
six minutes.

\paragraph{Passage selection.}
The six genres are news, academic writing,
classical fiction, speeches, dialogue and encyclopedia
entries. We exclude standalone verse because ASR
proved unreliable in a pilot. Chinese character
counts exclude punctuation and Latin script.
We use length groups only to describe the
benchmark, as prompt sources vary with length.

\paragraph{Speaker similarity.}
The speaker encoder takes 16\,kHz mono audio.
An ECAPA-TDNN maps 1,024-dimensional features
from WavLM-Large to a 256-dimensional speaker
embedding. For each window, SIM is the cosine
similarity between its embedding and that of the
original voice prompt.

We average SIM over non-overlapping minutes,
including a final partial minute of at least 3\,s.
Segments below $-45$\,dBFS are excluded from
this average. For 44 outputs from dots.tts-soar
shorter than 3\,s, we score the entire waveform
with the same embedding model. Five of these
outputs fall below the energy threshold, making
their scores difficult to interpret.

\paragraph{SIM Drop.}
For each of the 750 readings per system in
Table~\ref{tab:mean-and-endpoint-asv}, we subtract the closing
SIM score from the opening score, retaining
negative differences. For a reading lasting $T$
seconds, each window spans $\min(10,T/2)$ seconds.
The energy threshold for minute scores does
not apply to these windows. For the
one LongSpeak output and 133 dots.tts-soar
outputs shorter than 20\,s, we compare the first
and second halves against the same prompt.
All other readings use 10\,s windows.

\paragraph{Character errors.}
For Mandarin ASR, FunASR 1.3.14 processes each
reading at 16\,kHz. FSMN-VAD splits the waveform
into segments of up to 60\,s for recognition with
Paraformer-ZH. We concatenate the transcripts
in chronological order and convert the result
to simplified Chinese with \sourceid{zhconv} 1.4.3.
Before character alignment with \sourceid{jiwer} 2.6.0,
we strip whitespace and punctuation from both
strings, retaining English apostrophes. Empty
transcripts count as full deletions.

For each reading, CER is the sum of substitutions,
deletions and insertions divided by the number
of characters in the full reference. If the model
stops early, the same minimum-edit alignment
counts unread characters as deletions.

\newpage
\paragraph{Reading progress.}
We assign each substitution,
insertion or deletion to its position in the
reference. For a normalized reference of $n$
characters, the quarter boundaries are
$\lfloor jn/4\rfloor$ for $j=0,\ldots,4$. An insertion at
the end belongs to the last quarter. We divide
the error count in each quarter by the number
of reference characters in it and compute the
last-minus-first difference within each reading.

The mean deletion rate is 9.54\% with recorded
history and 2.13\% with on-policy history. Their
difference accounts for 89\% of the reduction
in mean CER, using unrounded rates. The counts
of stops at the block limit in Section~\ref{sec:history-results}
come from generation logs. ASR errors alone cannot
establish when or why generation stopped.

\paragraph{Paired comparisons.}
For the full benchmark, each bootstrap draw
samples 250 passages with replacement, keeping
all three prompts and both systems together.
For Figure~\ref{fig:matched-asv}, we first average over the
prompts that meet the duration and scoring
criteria for both systems within each passage.
We then resample the eligible passages 10,000
times, keeping the same draw across systems
and minutes. Intervals use the 2.5th and 97.5th
percentiles and reflect variation across passages
with the generated audio held fixed. For CER
comparisons by passage, we use total edits
across prompts to avoid rounding ties.

\paragraph{Short-form evaluation.}
For each test set, Table~\ref{tab:short-cloning} reports the lowest
mean CER across five runs and the SIM from that
run. Each utterance contributes one score per metric.

\clearpage
\twocolumn[{
\begin{minipage}{\textwidth}

\section{Acoustic conditioning across repeated readings}
\label{app:paired}
\centering
\captionsetup{type=figure}
\includegraphics[width=0.88\textwidth]{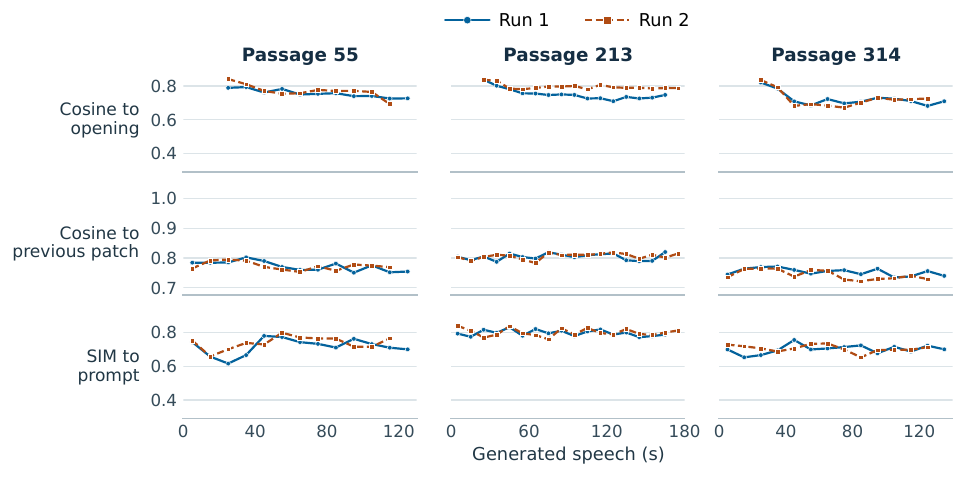}
\caption{Two readings of each L3 passage. The top rows compare the projected LM condition with
the opening mean and the preceding patch. The bottom row shows SIM relative to the prompt.
Points mark the centers of complete, non-overlapping 10\,s windows.}
\label{fig:l1traces}
\par\medskip
\includegraphics[width=0.88\textwidth]{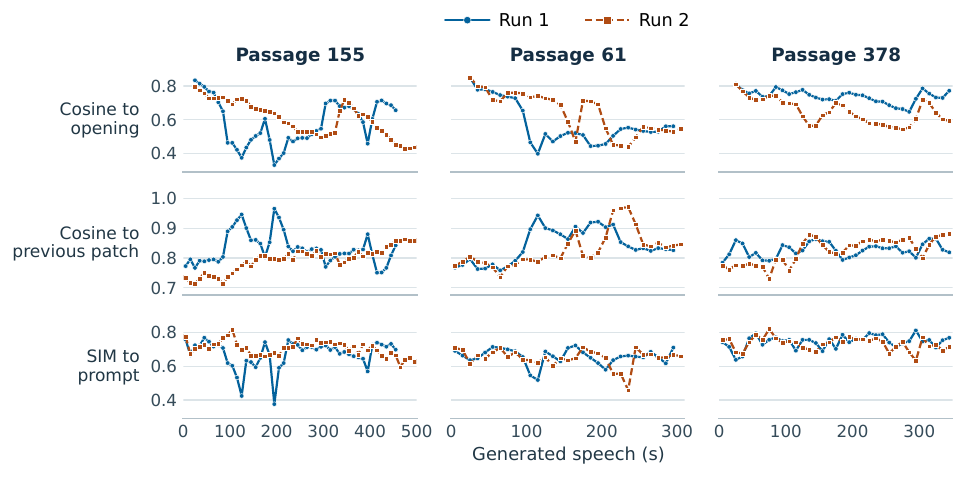}
\caption{Two readings of each L5 passage. For passage 61, the lowest SIM and highest local cosine
coincide at 110--120\,s in one reading and 230--240\,s in the other. The time axes differ across passages.}
\label{fig:l3traces}
\end{minipage}
}]

\paragraph{Paired readings.}
LongSpeak reads one passage per genre twice
with the same prompt (Figures~\ref{fig:l1traces} and~\ref{fig:l3traces}).
The six pair IDs in the index (Appendix~\ref{app:pairings})
are \sourceid{long_zh_55__v1}, \sourceid{long_zh_213__v1},
\sourceid{long_zh_314__v0}, \sourceid{long_zh_155__v0},
\sourceid{long_zh_61__v1} and \sourceid{long_zh_378__v2}.
All twelve readings receive the full text. The
six pairs yield 314 windows.

\paragraph{Conditioning signal.}
The DiT projects LM output $h_t$ to $c_t=Wh_t$
before adding the diffusion time embedding.
Since the first patch has no preceding generated
speech, we use the mean of the first 20\,s as our
reference, \mbox{$\bar c=\frac{1}{100}\sum_{t=1}^{100}c_t$}.

\newpage
The local cosine compares adjacent conditions.
The opening cosine compares each with $\bar c$.
\[
s_t^{\rm local}=\cos(c_t,c_{t-1}),\quad
s_t^{\rm open}=\cos(c_t,\bar c).
\]
We average patch cosines within each window
and report the opening cosine only after 20\,s.

\paragraph{Does a change in direction imply speaker drift?}
Across the six L3 readings, mean cosine similarity
to the opening falls by 0.078 from 20--40\,s to
100--120\,s, while mean SIM rises from 0.720 to
0.747. In four of the twelve readings,
the highest local cosine coincides with the lowest
SIM. A change in the direction of the projected
condition alone does not establish speaker drift.

\clearpage
\twocolumn[{
\begin{minipage}{\textwidth}
\centering
\captionsetup{type=figure}
\includegraphics[width=\textwidth]{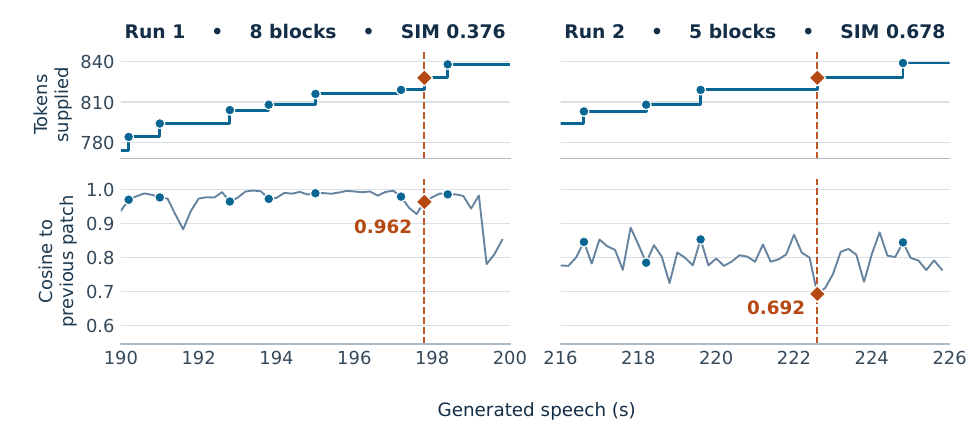}
\caption{Two windows selected after generation from readings of passage 155 with the same prompt.
Markers indicate the first audio patch after each new text block. The diamonds mark the same nine
tokens in both runs, advancing the text count from 819 to 828. The lower panels show the cosine
between consecutive projected LM conditions. SIM is measured over each full 10\,s window.}
\label{fig:boundary}
\end{minipage}
}]

\paragraph{Two readings of the same text block.}
The highlighted block in Figure~\ref{fig:boundary} arrives at
197.8 and 222.6\,s. The cosine between the
projected conditions immediately before and
after the block is 0.962 in one reading and 0.692
in the other. This difference is the third largest
in absolute value among 213 matched blocks
(median absolute difference 0.049).

In the first reading, eight new text blocks
arrive during a 10\,s window with a SIM score of
0.376, compared with 0.678 in the second window.
Text exhaustion cannot explain this case.
Timing and prosody also differ between readings,
so the comparison does not isolate the effect of
acoustic history.

\section{Testing the timing of text requests}
\label{app:timing}

\subsection{How much does the lead change?}

This timing study uses an internal test set
separate from Long-VoiceClone-ZH. Each of
the 30 Mandarin passages (208--634 Chinese
characters) is paired with ten voice prompts.
The Adaptive Interleaving model trained for
60,000 steps without a KV window generates
all 300 readings.

For each reading, we recover the time $a_i$ at
which each noninitial block entered the LM.
The first character of the block serves
as the reference point. We align the generated
speech to the input using Paraformer timestamps
after generation. To reduce ambiguity, we accept
an onset $\tau_i$ only for a Chinese character in
the interior of a run of at least four consecutive
exact matches. This leaves 11,824 of 13,221
block boundaries for Figure~\ref{fig:timing}(b).
Unmatched regions may contain reading errors.

\begin{table}[!ht]
\centering
\small
\setlength{\tabcolsep}{2.5pt}
\begin{tabular*}{\columnwidth}{@{\extracolsep{\fill}}lrrrr@{}}
\hline
Onset (s) & Blocks & Readings & Fixed 2:1 & Adaptive \\
\hline
0--30   & 3,032 & 300 & 11.12  & 0.55 \\
30--60  & 3,329 & 298 & 30.85  & 0.49 \\
60--90  & 2,357 & 256 & 51.84  & 0.57 \\
90--120 & 1,677 & 196 & 72.78  & 0.57 \\
$\geq 120$ & 1,429 & 117 & 103.55 & 0.55 \\
\hline
\end{tabular*}
\caption{Median text lead (seconds) in Figure~\ref{fig:timing}(b).
Each row groups matched blocks by the spoken onset
of their first character and counts the readings that
contribute at least one block. Fixed 2:1 is replayed
on the speech generated by Adaptive Interleaving.}
\label{tab:lead-by-onset}
\end{table}

Let $p_i$ be the zero-based position of the first
token of block $i$ in the transcript. Three schedules
share the same speech and the same positions.
The learned schedule uses the observed $a_i$.
Fixed 2:1 would deliver that token at
$0.2\lfloor p_i/2\rfloor$ seconds. For a third schedule,
we give a constant-rate reader access to the
entire reading in hindsight. For each reading
separately, we fit the line
\[
  (r^*,b^*)=\arg\min_{r\geq 0,\,b}
     \sum_i |\tau_i-(r p_i+b)|.
\]
This continuous schedule can choose any initial
offset. The offset cancels in changes of lead.
The same fitted rate applies at every interval.
Neither replay generates new audio.

For each schedule, we compute $|d_{i+k}-d_i|$
from Equation~\ref{eq:lead}, taking $i$ to index block
starts. The same 6,578 starting positions in 298
readings have aligned endpoints at all four
distances. We average over starts in each reading,
then over prompts for each passage, then over
the 30 passages. Table~\ref{tab:span} shows how
a fitted rate can reduce the overall mismatch
yet leave substantial local variation.

\begin{table}[!ht]
\centering
\small
\setlength{\tabcolsep}{4pt}
\begin{tabular*}{\columnwidth}{@{\extracolsep{\fill}}lrrrr@{}}
\hline
Schedule & $k=1$ & $k=2$ & $k=4$ & $k=8$ \\
\hline
Fixed 2:1 & 1.772 & 3.554 & 7.113 & 14.175 \\
Fitted rate & 0.394 & 0.554 & 0.783 & 1.065 \\
Adaptive Interleaving & 0.120 & 0.121 & 0.127 & 0.131 \\
\hline
\end{tabular*}
\caption{Mean absolute change in text lead (seconds)
over $k$ blocks, measured on the same speech timelines.}
\label{tab:span}
\end{table}

Even when we optimize the constant rate separately
for each reading to minimize the mean absolute
change in text lead over eight blocks, this change
averages 0.967\,s, compared with 0.131\,s for
Adaptive Interleaving. The learned schedule yields
a smaller mean absolute change in all 298 eligible
readings.

\subsection{Shifting one text block}

The timing comparison above describes a full
reading. To isolate a single decision, we replay
one LongSpeak reading of each of passages 55,
213 and 314 from Appendix~\ref{app:paired}. At each
eligible boundary we retain the original prefix
and move a single block two patches earlier or
later. We preserve the text in the block, the
sequence of acoustic inputs to the LM and the
inference cache policy. After the block, the
first audio position where the model predicts
\textsc{switch} determines its next request. No
subsequent text is supplied before that decision.

The preceding and following audio blocks must
each contain at least three patches so that both
shifts leave at least one patch on either side.
We exclude the first and final text blocks and
require at least eight audio patches after the
original next request. All 182 eligible boundaries
yield a prediction in each condition. Unshifted
replay reproduces the recorded next request at
178 boundaries. The other four differ by one
patch. We use this unshifted replay as the control
for both interventions.

\begin{table}[!ht]
\centering
\small
\setlength{\tabcolsep}{3pt}
\begin{tabular*}{\columnwidth}{@{\extracolsep{\fill}}lrrr@{}}
\hline
Intervention & Same patch & Within one & Mean $|\delta|$ \\
\hline
0.4\,s earlier & 121/182 & 156/182 & 148\,ms \\
0.4\,s later & 132/182 & 180/182 & 60\,ms \\
\hline
Both & 253/364 & 336/364 & 104\,ms \\
\hline
\end{tabular*}
\caption{Change $\delta$ in the next request time relative
to unshifted replay. The third column includes exact
matches and shifts of one 200\,ms patch.}
\label{tab:shift}
\end{table}

Early delivery sometimes brings the next
request forward by more than the intervention
itself. The largest absolute change is 3.2\,s.
These are repeated observations from three
readings. Holding the audio fixed isolates the
request policy and leaves open how speech
would change under free generation.

The free generations in Table~\ref{tab:mean-and-endpoint-asv}
measure reading accuracy separately. Neither
replay estimates the causal effect of text lead
on CER.

\clearpage
\section{Matching reading progress}
\label{app:progress}

The last ten seconds of two readings can cover
different words. For each text--prompt pair,
we find the earliest and latest non-overlapping
40-character spans of the reference that we can
align in both readings.

\paragraph{Matching the words.}
Paraformer with voice activity detection supplies
timestamps for this analysis. We align each
transcript to the reference by minimum edit
distance after case folding and removing
non-alphanumeric characters. Each span must
begin and end on an exact match without cutting
a token. Each span must contain an eight-character
sequence that appears exactly once in the reference and in
each system's original and timestamped transcripts.
Each timestamped transcript may contain at most
eight edits within the span. Each audio segment
must last 4--16\,s with no gap longer than 1.5\,s
between recognized tokens. The two readings of
a span need not have the same duration.

\paragraph{Scoring.}
For each system, we subtract the SIM of the later
span from that of the earlier span, using the
original prompt and speaker verification model.
Full-passage CER still uses the original transcripts. Table~\ref{tab:aligned-asv} compares this measure
with the original endpoint scores. We average
over retained prompts within each passage,
then over passages. Intervals use 20,000 paired
bootstrap draws over passages.

\begin{table}[!ht]
\centering
\small
\setlength{\tabcolsep}{3pt}
\begin{tabular*}{\columnwidth}{@{\extracolsep{\fill}}lrrr@{}}
\hline
Pairs & $n$ & Recorded & LongSpeak \\
\hline
\multicolumn{4}{@{}l}{\emph{Opening and closing audio windows}}\\
All & 750 & 0.2285 & 0.0513 \\
No stops at the limit & 595 & 0.1112 & 0.0514 \\
Both CERs below 20\% & 546 & 0.1142 & 0.0484 \\
Both criteria & 534 & 0.1018 & 0.0488 \\
\hline
\multicolumn{4}{@{}l}{\emph{Earliest and latest matched text spans}}\\
All aligned & 749 & 0.1024 & 0.0487 \\
No stops at the limit & 594 & 0.0992 & 0.0530 \\
Both CERs below 20\% & 546 & 0.0966 & 0.0503 \\
Both criteria & 534 & 0.0960 & 0.0508 \\
\hline
\end{tabular*}
\caption{Mean SIM Drop for the two post-training runs.
Each row counts text--prompt pairs. The two filters
overlap. One pair lacks two alignable spans.}
\label{tab:aligned-asv}
\end{table}

The 534 pairs meeting both criteria cover 238
passages. Requiring the first span to start in the
first tenth of the text and the last span to end in
the final tenth leaves 518 pairs. The difference
in mean SIM Drop remains 0.0445
(95\% CI 0.0360--0.0530). These comparisons
cover only alignable speech and may miss
degradation that makes speech unintelligible.

\paragraph{Endpoint scores.}
Across all 750 pairs, LongSpeak's mean SIM starts
slightly lower than that of the model trained on
recorded histories and ends 0.171 higher.

\paragraph{Stops at the block limit.}
Let $g_i$ be the endpoint SIM Drop with recorded
histories minus that with on-policy histories for
pair $i$. The 155 pairs in which either model stops
at the block limit form a set $S$. Their share of
the overall gap is $\sum_{i\in S}g_i/\sum_i g_i =
74.9\%$. All 250 passages contribute three prompts
to this calculation. This share describes where
the gap occurs, without attributing it to the stop
itself.

\section{Replaying generated histories}
\label{app:probe}

\paragraph{Speakers.}
In this internal study, one speaker contributes
43 disjoint pairs from seven recordings. The
other nine contribute three pairs each. The two
groups have 8,021 and 2,141 patches of B, with
medians of 190 and 84 per pair (Table~\ref{tab:probe-groups}).

\begin{table}[!ht]
\centering
\small
\setlength{\tabcolsep}{1.4pt}
\begin{tabular*}{\columnwidth}{@{\extracolsep{\fill}}lrrrr@{}}
\hline
& \multicolumn{2}{c}{1 speaker (43 pairs)} & \multicolumn{2}{c@{}}{9 speakers (27 pairs)}\\
\cline{2-3}\cline{4-5}
Metric & Rec. & On-policy & Rec. & On-policy \\
\hline
$D_1$ & 65.417 & 4.850 & 78.384 & 8.928 \\
$\bar D_{2\text{--}5\,\mathrm{s}}$ & 2.355 & 0.272 & 2.396 & 0.604 \\
$\bar D_{j>1}$ & 1.211 & 0.128 & 2.151 & 0.467 \\
MSE & 0.8320 & 0.8306 & 0.8259 & 0.8184 \\
MSE$_1$ & 1.1568 & 1.0676 & 1.2171 & 1.1113 \\
MSE$_{j>1}$ & 0.8290 & 0.8283 & 0.8201 & 0.8140 \\
\hline
\end{tabular*}
\caption{Replay results by group in the units of Table~\ref{tab:probe}.
Rec.\ denotes training on recorded histories. For
$j>1$, disagreement falls by 89.5\% and 78.3\%.}
\label{tab:probe-groups}
\end{table}

\paragraph{Replay.}
Acoustic patches and request times can vary.
Both models rebuild their KV caches for each
history (Section~\ref{sec:rollout}). We fix B's speaker embedding,
text schedule, latents and Gaussian noise across
replays. At $t\in\{0.25,0.50,0.75\}$ the decoder
predicts $v_j^*=z^B_j-\epsilon_j$ from $(1-t)\epsilon_j+t z^B_j$
and B's recorded prefix through patch $j-1$.

\paragraph{Aggregation.}
Within each pair, we average over $8\times32$
coordinates, three flow times and patches per
interval. MSE also averages over both histories.
All pairs cover patches 11--25 (2--5\,s) within
$j>1$. For means across speakers, the reduction
is $1-D_{\rm on}/D_{\rm rec}$. We resample 10 speakers
with replacement 20,000 times, keeping all pairs
and both models together. The 95\% interval uses
the 2.5th and 97.5th percentiles. Velocity can
vary with timing, prosody and speaker identity.

\end{document}